\documentclass[aps,prd,onecolumn,12pt]{revtex4-2}
\usepackage{xcolor}
\definecolor{Gray}{gray}{0.85}
\definecolor{LightCyan}{rgb}{0.88,1,1}
\usepackage[colorlinks,linkcolor={red},citecolor={blue}]{hyperref}
\usepackage{eurosym}
\usepackage{graphicx}
\usepackage{amsmath}
\usepackage{amssymb}
\usepackage{tensor}
\usepackage{amsfonts}
\usepackage{bm}
\usepackage{hhline}
\usepackage{float}

\usepackage{multirow}

\def\be{\begin{equation}}
	\def\ee{\end{equation}}
\def\bea{\begin{eqnarray}}
	\def\eea{\end{eqnarray}}

\begin{document}
\title{ The Layzer–Irvine Equation: A Cosmic Tool }
\author{Cláudio Gomes}
\email{claudio.gomes@fc.up.pt}
\affiliation{Centro de Física das Universidades do Minho e do Porto, Rua do Campo Alegre s/n, 4169-007 Porto, Portugal}
\affiliation{Institute Okeanos, Rua Professor Doutor Frederico Machado 4, 9900-140 Horta, Portugal}

\date{\today}

\begin{abstract}
We review the Layzer-Irvine equation, also known as Dmitriev-Zeldovich equation, as an energy-balance relation for non-relativistic self-gravitating inhomogeneities embedded in a cosmic expanding background. We discuss its assumptions, physical interpretation and limitations. We then review extensions in interacting dark-sector models and modified gravity, with particular attention to how additional forces, non-conservation laws or dark-energy perturbations modify the virial relation. We discuss the issue of nonvirialised systems as well as observational constraints we can impose into the models. Finally, we comment on the relation between cosmic energy balance, negative heat capacity and gravothermal evolution.
\end{abstract}
\maketitle

\section{Introduction}

Gravity is one of the four fundamental interactions long studied, yet not fully understood. The Newtonian mechanics needed improvements in order to correctly address systems with velocities close to the speed of light and to agree with electromagnetism, leading to the birth of Special Relativity. Later on, this had to be further extended to describe gravitational phenomena at solar system level, where spacetime could no longer be considered flat, from which General Relativity (GR) was introduced and so far is the best theory to describe gravity since it also encompasses the previous scenarios. Despite its successes \cite{CMWill,BertolamiGR:2014}, at larger scales new obstacles appear, namely with the missing mass effect on galaxies and the late time acceleration of the Universe, known as the dark matter and the dark energy problems, respectively. Additionally, no quantum high energy completion of GR seems to be consistent so that either GR or Quantum Physics need improvements. There are also further issues, namely the so-called cosmological constant problem, and the existence of singularities, among others.

To account for astrophysical and cosmological data, either one has to introduce the dark components (dark matter and dark energy) so that GR accounts for data, or one has to extend GR including higher order curvature terms, new degrees of freedom or further spacetime properties. As for the former case, the most known model is the Standard Cosmological $\Lambda$CDM model which incorporates Cold Dark Matter (CDM) with non-relativistic particles to be found, and a Cosmological Constant as Dark Energy. However, the excess of satellite galaxies predicted by numerical simulations on CDM in contrast with observations, the lack of evidence for usual DM candidates in direct experiments as LUX and XENON \cite{DMreview,WIMPreview} may favour alternative DM models.

The experimental discovery of the Higgs boson has opened an infinite number of windows to new physics \cite{Higgsportal}. In particular, one can consider self-interacting dark matter produced from the decay of the Higgs \cite{Bento:2000} or even the possibility of successfully unifying dark matter and dark energy by the decay of the Higgs into a hypothetical particle of a quintessence field \cite{Bertolami:2008}. Another model generalises the Chaplygin gas, originally proposed to describe adiabatic processes, with motivations on a generalised d-brane, and allows for unifying DM to DE and for describing different epochs on the Universe \cite{Bento:2002,Bilic:2002}. A new approach on dark matter suggests a Bose condensate with wave-like structure has large De Broglie wavelengths such that it can be treated classically \cite{Hui:2021,Pozo:2021}. As a solution for the excess of satellite galaxies problem, warm dark matter has alternative DM candidates such as sterile neutrinos and gravitinos and non-thermally produced Weakly Interacting Massive Particles (WIMP) \cite{SterileNeutrinos,WDM}.

On the other hand, if gravity is not fully described by General Relativity, then we need to seek beyond it, either adding new degrees of freedom (scalar, vector, or tensor), non-local terms, further spacetime properties as torsion or non-metricity, among other possibilities \cite{Capozziello:2011,Odintsov:2011,Odintsov:2017}. The simplest gravity model is found by replacing the scalar curvature by a generic function of it in the action functional. These are the so-called $f(R)$ theories \cite{fR1,fR2}, which can be further extended by including non-minimal couplings with the matter Lagrangian or with the trace of the energy-momentum tensor \cite{nmc:2007,fRL,fRT}. One can also consider two scalar curvatures where one is built from the metric field and Levi-Civita connection, while the other is built from another connection, which is the hybrid metric-Palatini gravity model \cite{HMP,GHMP}. Another possibility concerns considering non-minimal couplings with the Weyl connection \cite{nmcWeyl}, or the most general scalar-tensor theory with up to second order derivatives in the metric field equations, also known as Horndeski gravity (and its Degenerate Higher Order Scalar Theory, or DHOST) \cite{Horndeski,DHOST}. We can formulate gravity in a spacetime where either torsion or non-metricity plays a central role \cite{Torsion,Teleparallel}, which are shown to be equivalent to GR at least at 4 dimensions \cite{Trinity,Trinity2}. Other more complex alternatives include the so-called Cotton Gravity which resorts to a rank-three tensor that measures the deviation of a spacetime from being conformally flat \cite{CottonGravity}.

Fortunately, we live in a multimessenger era, where information from various sources, namely inflation, gravitational waves, solar system, helioseismology, among others, allow for discriminating between models \cite{Planckmodels,NMCInflation,ExoticInflation,GW1,GW2,GW3,GW4,NMCGW, GHMPGW,Helioseismology, Cassini,ShadowsGomes,SolarGomes}. Moreover, theoretical arguments and the so-called de Sitter swampland conjecture are useful approaches to further narrow down the available models \cite{HorndeskiWitten,SwamplandHMP,SwamplandNMC}. However, most Dark Matter and Dark Energy models and modified gravity models still have degeneracies and cannot be falsified. Therefore, complementary analysis and constraints are needed.

A widely known astrophysical tool to study gravitationally bound systems is the virial theorem. In the cosmological context, its generalisation is known as the Layzer-Irvine equation \cite{Layzer:1963, Irvine:1961, Irvine:1965}, or the Dmitriev-Zeldovich equation \cite{Zeldovich:1964en} as it has been independently derived as well, or even the cosmic virial/cosmic energy equation \cite{Peebles:1976}. This equation deals with how the energy of the cosmic system is partitioned between its kinetic and potential energies. In its original form, the cosmic energy equation accounts for the evolution of the energy of a system of non-relativistic particles considered as local inhomogeneous in a otherwise homogeneous and isotropic Universe, which interacts only through gravity, until the virial equilibrium is reached for a sufficiently relaxed gravitationally bound system, where we retrieve the standard virial theorem. Deviations from the standard virial relation may signal evidence for dark matter, or modified gravity. This approach has been used to propose dark matter \cite{Zwicky}, to study interactions between the dark sector in galaxy clusters such as Abell 586 and Abell 1689 \cite{Bertolami:2007,Bertolami:2009, Bertolami:2012,Balfagon:2009}, to study the effects of the dark sector on structure formation \cite{He:2010,Avelino:2012,Gomes:2013}, for discrete Newtonian dynamics \cite{EllisGibbons}, for scalar-tensor theories \cite{Winther:2013,Winther:thesis}, for modified gravitational potentials that include effects of the cosmic expansion of the form $\phi=\phi(a,|\vec{r_1}-\vec{r_2}|)$, where $a$ is the scale factor \cite{Shtanov:2010}, and to analyse alternative gravity models such as $f(R)$ gravity \cite{Lobo:2008}, or the non-minimal matter-curvature coupling gravity model and its agreement with the Abell 586 cluster \cite{Gomes:2014}, among other works. Moreover, this equation is used in cosmological N-body numerical simulations in order to assess the accuracy in the non-linear regime \cite{Joyce,Benhaiem,List,Klos}.

This work is organised as follows. We introduce the virial theorem in Sec. \ref{sec:virial}, so we can discuss its cosmic version in Sec. \ref{sec:LI}. Then, we present the generalisations in Sec. \ref{sec:generalised}, and discuss how nonvirialised systems can be studied in Sec. \ref{sec:nonvirialised}. We then discuss how observational constraints from relaxed and spherically symmetric clusters of galaxies can be used in Sec. \ref{sec:abell586}, and how this equation is associated with the gravothermal catastrophe in Sec. \ref{sec:gravothermal}. Finally, we draw our conclusions and outlook in Sec. \ref{sec:conclusions}. We shall use units such that the speed of light is unity, $c=1$.
%%%%%%%%%%%%%%%%%%%%%%%%%%%%%%%%%%%%%%%%%%
% VIRIAL THEOREM
%%%%%%%%%%%%%%%%%%%%%%%%%%%%%%%%%%%%%%%%%%

\section{Virial Theorem}\label{sec:virial}

\subsection{Considerations}

In mechanics, the virial theorem is a statistical outcome which relates times averages of the kinetic, K, and potential, U, energies, that for a conservative system, for which the potential energy scales as $U\propto r^{-n}$, with $n$ some integer, obey \cite{Goldstein,Herdeiro1}:
\begin{equation}
    \label{eqn:virial}
    \left< K\right>=-\frac{n}{2}\left<U\right>~.
\end{equation}

The word "virial" comes from the latin "vis" and is associated with the concepts of force or energy. In the 19th century, Rudolf Clausius coined the right-hand side of the former equation as "virial" (actually, originally expressed in terms of a force acting on each particle of the system $-1/2\sum_i\left<\vec{F}_i\cdot \vec{x}_i\right>$) \cite{virialClausius}. Lord Rayleigh later derived a theorem analogous to the virial theorem, in which the radial projections of the forces entering Clausius' virial are replaced by their moments about the origin: for a system in equilibrium, the sum of the moments of the external forces balances the contribution of the internal pairwise forces weighted by the sine of twice the angle between the line of junction and the force, and the corresponding dynamical identity involves the antisymmetric combination of the coordinates and velocities, in the same role that the kinetic energy plays in the standard theorem \cite{Rayleigh1900}. Rayleigh suggested that this analogue could find application in the molecular theory of the viscosity of gases, just as the virial underlies hydrostatic pressure.

We note that for inverse square law forces, $n=1$. Moreover, it is immediate to see that for a proper time interval, $\Delta t=t_f-t_i$, the previous time average is an integral identity, and the virial theorem holds for arbitrary accuracy, regardless whether the motion is periodic or not \cite{Goldstein,Herdeiro1}:
\begin{equation}
    \frac{1}{\Delta t}\int_{t_i}^{t_f}\left(K+\frac{n}{2}U\right)dt=0~,
\end{equation}
which is the conservative system formulation of the Clausius' virial theorem. Pollard improved this argument of periodicity by proving a sharp form of the virial theorem, establishing that the relevant time averages are well defined for bounded motions in homogeneous potentials, with no assumption of periodicity or quasiperiodicity \cite{Pollard1964}.

This theorem has a quantum version which has been formulated by Vladimir Fock, resorting to the Ehrenfest theorem, for stationary states \cite{Fock}:
\begin{equation}
    2\left<K\right>=\sum_j\left<X_j \frac{dU}{dX_j}\right>~,
\end{equation}
where the kinetic energy is given by $K=\sum_jP_j^2/2m_j$, with the momentum being $P_j=-i\hbar \dfrac{d}{dX_j}$.

Naturally, the virial theorem has been extended to quantum field theory, mostly because of the scaling properties. Let us perform the following coordinate transformation $x \to a x$, then one has $K\to a^2 K$ and $U\to a^n U$. In fact, for $n=1$ and choosing the interval $\Delta t$ to be the period, one can show that this is a variational problem with periodic boundary conditions, hence the scaling property of the virial theorem. This is particularly relevant given the so-called Derrick argument, which is a scaling argument that acts against the existence of stable time-independent soliton-like solutions in 3 or higher spatial dimensions in periodic non-linear waves such as non-linear Schrodinger, non-linear Klein-Gordon, or Kortweg-De Vries equations, unless very specific conditions are met \cite{Derrick}. An integral formulation is called Pokhozhaev's identity \cite{Pokhozhaev}.

It has been shown that one must consider a non-trivial contribution from boundary terms to the correct form of the virial theorem in relativistic gravity, such as the Gibbons-Hawking-York for General Relativity. However, a specific choice of coordinates and parameterising metric functions leads both the gravity sector and the boundary term in the action to be non-contributing, hence only the matter sector defining the virial relation \cite{Herdeiro1}. Moreover, from Derrick's argument, stationary, axisymmetric asymptotically flat black hole and solitonic solutions in General Relativity were considered to find a master virial equation in a specific gauge but independently of the matter content form \cite{Herdeiro2}.

\subsection{Classical Derivation}

Let us consider a collection of $N$ particles with masses $m_i$, positions $\vec{x}_i$, velocities $\dot{\vec{x}}_i$, and forces acting on them $\vec{F}_i$. We now define the Clausius virial:
\begin{equation}
    G=\sum_{i=1}^Nm_i\dot{\vec{x}}_i\cdot\vec{x}_i~.
\end{equation}

We now take the first time derivative of the virial and we note the masses are constant, thus:
\begin{eqnarray}
    \frac{dG}{dt}&&=\sum_{i=1}^N\left(m_i\ddot{\vec{x}}_i\cdot\vec{x_i}+m_i||\dot{\vec{x}}_i||^2\right)   \nonumber\\
    &&=\sum_{i=1}^N\left(\vec{F}_i\cdot\vec{x}_i+2K_i\right)~,
\end{eqnarray}
where $||\dot{\vec{x}}||$ is the norm of the velocity vector and $K_i$ is the kinetic energy of each particle.

The virial does not diverge for bound systems, hence the average of its time derivative vanishes for a sufficiently long time $\Delta t$:
\begin{equation}
    \left<\frac{dG}{dt}\right>=\frac{1}{\Delta t}\int_0^{\Delta t} \frac{dG}{dt}dt=\frac{G(\Delta t)-G(0)}{\Delta t}\underset{\Delta t\to +\infty}{\to} 0~.
\end{equation}

Hence,
\begin{equation}
    2\left<K\right>=-\left<\sum_{i=1}^N\vec{F}_i\cdot \vec{x}_i\right>~,
\end{equation}
which for a conservative system, where the force is a gradient of a potential, $V$, and assuming that the potential is a power-law, $V\propto r^{-n}$, then we arrive at the scalar virial theorem of Eq. (\ref{eqn:virial}).

\subsubsection{Tensor virial theorem}

For continuous systems, the virial relation can also be found (see e.g. Ref. \cite{BinneyTremaine} for the derivation). Considering a continuous mass distribution with density $\rho(\vec{x},t)$ and velocity field $\vec{v}(\vec{x},t)$, the tensor virial theorem has the form \cite{BinneyTremaine}:

\begin{equation}
    \frac{1}{2}\frac{d^2I_{ij}}{dt^2}=2K_{ij}+\Pi_{ij}+W_{ij}~,
\end{equation}
where $I_{ij}=\int_V \rho x_i x_j d^3x$ is the moment of inertia tensor, $K_{ij}=\frac{1}{2}\int\rho v_i v_jd^3x$ is the tensor kinetic energy, $\Pi_{ij}$ is the isotropic pressure tensor, and $W_{ij}:=-\int x_i\rho\frac{\partial \Phi}{\partial x_j}d^3x$ is the potential energy tensor.

We note that this is the tensor virial theorem for an isolated, self-gravitating fluid with vanishing surface terms. The neglect of surface terms is a non-trivial assumption in astrophysical applications. For galaxy clusters, in particular, accretion, external pressure, velocity anisotropy, rotation, and non-thermal components may lead to corrections to the simple virial relation \cite{Parker:1954}. This is one of the reasons why departures from the standard virial condition cannot be interpreted unambiguously as evidence of new physics without modelling the dynamical state of the system. The virial theorem can also be recovered from the moment hierarchy of the kinetic description itself. Starting from the Jeans equations supplemented by the second correlation moments of the gravitational field strength, one can build a hydrodynamic model of small acoustic oscillations of a stellar cloud, in which one longitudinal and two transverse branches appear. Moreover, the requirement that the velocity of the transverse modes vanish then provides a boundary condition for the stability of the cloud, and the critical radius of the spherical cloud obtained in this way is precisely consistent with the virial theorem \cite{Stupka2023}

For a relaxed system, the time average of the second time derivative of the inertia tensor vanishes, and we get the tensor virial equation:
\begin{eqnarray}
    2\left<K_{ij}\right> +\left<\Pi_{ij}\right> +\left<W_{ij}\right>=0~,
\end{eqnarray}
from which we can take the trace and get a scalar virial relation:
\begin{equation}
    2K+3\Pi+W=0~.
\end{equation}

\subsection{Zwicky and the virial theorem}

Zwicky’s analysis of the Coma cluster, also known as Abell 1656, remains one of the earliest and most influential uses of the virial theorem as a mass estimator beyond stellar scales. By comparing the kinetic energy inferred from galaxy velocity dispersions with the gravitational binding energy expected from the luminous mass, Zwicky concluded that the cluster required a substantial amount of unseen matter, which he referred to as “dunkle Materie”. Although the numerical estimates were based on the observational data and modelling assumptions available at the time, the argument anticipated the modern use of galaxy clusters as laboratories for testing gravitational mass, luminous matter and possible dark components \cite{Zwicky,Smith,Rubin}.

The initial Zwicky sample included seven mains galaxies. We now compute his reasoning with the current knowledge of about 1000 galaxies in that cluster. In fact, assuming the Coma cluster to be a sum of $N$ particles of mass $m$, equal to a total mass of $M$, and knowing that it comprises 1000 galaxies with average velocities between $1500$ and $2000 ~km/s$, and individual masses of about $2\times 10^{43}~g$ within a radius $R \sim 10^{24} ~cm$, he has computed the total mass to be $M =N\times m \sim 2\times 10^{46}~g$.
The virialised system has an average kinetic energy given by:
\begin{equation}
    K=\frac{1}{2}M\left<v^2\right>~,
\end{equation}
whilst, assuming spherical shape and a constant energy density, the potential energy of the mass distribution is
\begin{equation}
    U=-\frac{3}{5}\frac{GM^2}{R}~,
\end{equation}
from which the virial mass can be estimated, namely:
\begin{equation}
    M_{vir}=\frac{5R}{3G}\left<v^2\right> \sim 1.06\times 10^{48}~g~.
\end{equation}

Hence, a discrepancy is found between the estimated virial mass and the observed luminous mass. In fact, we can write the virial mass as a sum of the luminous part with a dark one $M_{vir}=M_{Coma}+M_{DM}$, such that $M_{DM}\sim 0.9M_{vir}$.

This numerical estimate should be looked at with care, as it is based on simple assumptions. Modern virial mass estimates depend on the density profile, velocity anisotropy, projection effects and the dynamical state of the cluster.

%%%%%%%%%%%%%%%%%%%%%%%%%%%%%%%%%%%%%%%%%%
\subsection{Quantum Virial Theorem}
%%%%%%%%%%%%%%%%%%%%%%%%%%%%%%%%%%%%%%%%%%

The virial theorem also has a quantum-mechanical formulation. Although the classical theorem follows from the time evolution of the virial of Clausius, its quantum counterpart follows from the Heisenberg equation of motion, or equivalently from Ehrenfest-type relations. For a non-relativistic system described by the Hamiltonian \cite{CohenTannoudji}
\begin{equation}
    \hat{\mathcal{H}}=\sum_i\frac{\hat{\vec{p}}_i^2}{2m_i}+V_i(\hat{\vec{r_1}},\hat{\vec{r_2}},\dots,\hat{\vec{r}}_N)~,
\end{equation}
where $\hat{\vec{p}}=-i\hbar\frac{d}{d\hat{\vec{r}}}$ is the momentum operator, and $\hat{\vec{r}}$ is the position operator, one can introduce the Hermitian generator of scale transformations,
\begin{equation}
\hat{D} = \frac{1}{2} \sum_i \left(\hat{\vec{r}}_i\cdot \hat{\vec{p}}_i + \hat{\vec{p}}_i\cdot \hat{\vec{r}}_i \right) 
\end{equation}

Using the Heisenberg equation, one obtains
\begin{equation}
\frac{d}{dt}\langle \hat{D}\rangle = 2\langle \hat{K}\rangle - \left\langle \sum_i \hat{\vec{r}}_i\cdot \nabla_i V \right\rangle ~,
\end{equation}
where
\begin{equation}
\hat{K} = \sum_i \frac{\hat{\vec{p}}_i^2}{2m_i}
\end{equation}

is the kinetic-energy operator. For a stationary bound state, the expectation value of a time-independent operator has no secular time dependence, provided the relevant expectation values are finite and the boundary terms vanish. The quantum virial theorem then gives
\begin{equation}
2\langle \hat{K}\rangle = \left\langle \sum_i \hat{\vec{r}}_i\cdot \nabla_i V \right\rangle
\end{equation}

This is the direct quantum analogue of the classical virial theorem. If the potential is a homogeneous function of degree $-n$, i.e., $V(\lambda \vec{r}_1,\lambda \vec{r}_2,\ldots) = \lambda^{-n} V(\vec{r}_1,\vec{r}_2,\ldots)$, Euler’s theorem for homogeneous functions implies that $\sum_i \vec{r}_i\cdot \nabla_i V =- nV$.

The virial relation therefore becomes
\begin{equation}
2\langle \hat{K}\rangle = -n\langle V\rangle~.
\end{equation}

For a harmonic oscillator potential, one has $n=-2$, hence
\begin{equation}
\langle \hat{K}\rangle = \langle V\rangle ~,
\end{equation}
whilst for Coulomb or Newtonian gravitational interactions, the potential is homogeneous of degree $n=1$, and hence 
\begin{equation}
2\langle \hat{K}\rangle + \langle V\rangle = 0~.
\end{equation}

This result is particularly important in atomic, molecular and gravitational problems because it fixes the relation between kinetic and potential energies without solving the full dynamics in detail. In quantum chemistry, the virial theorem provides a stringent consistency check on approximate wavefunctions and electronic-structure computations. Slater used the virial theorem in the molecular structure analysis, emphasizing its relevance for chemical binding and molecular energetics \cite{Slater:1933}. The related Hellmann–Feynman theorem, discussed by Feynman in his work on molecular forces, provides another route to force and virial relations in quantum systems \cite{Feynman:1939}.

For Coulomb many-body systems, the interpretation requires some care. In atoms, where the nucleus is often treated as fixed and the electrons move in an external Coulomb field, the usual relation between kinetic and potential energies is recovered for exact stationary states. In molecules treated in the Born–Oppenheimer approximation, the electronic Hamiltonian depends parametrically on the nuclear positions. Away from equilibrium, additional terms associated with forces on the nuclei may appear. At equilibrium, where the forces on the nuclei vanish, the familiar Coulomb virial relation is recovered for the total molecular energy. This is one reason why the virial theorem is widely used as a diagnostic for the quality of variational and approximate molecular wavefunctions.

The quantum virial theorem can also be understood through scaling arguments. Under a coordinate scaling of the wavefunction, the kinetic and potential terms scale differently. For an exact stationary state, the energy is stationary with respect to such scale transformations, and this stationarity condition yields the virial relation. This scaling viewpoint is particularly useful in density-functional theory, where exact density functionals must satisfy virial and scaling constraints. The virial theorem can be shown to impose exact restrictions on density functionals and on the exchange-correlation potential, making it an important constraint in the construction and assessment of approximate functionals \cite{LevyPerdew:1985}.

The theorem admits broader generalizations. The so-called hypervirial theorem replaces the dilation generator by more general operators and yields families of expectation-value identities for stationary quantum states. These relations are useful in perturbation theory and in the calculation of expectation values without explicit evaluation of the full wavefunction. A systematic discussion of both the classical and quantum hypervirial theorems can be seen in Ref. \cite{Hirschfelder:1960}.

It is worth noting that the virial relation is not merely a classical mechanical identity, but follows from a deeper scaling property of bound states. Moreover, it clarifies the role of kinetic energy in systems where pressure or support against gravitational collapse may have a quantum origin. In self-gravitating quantum systems, such as non-relativistic bosonic configurations or wave-like dark-matter models, the kinetic term may represent gradient or uncertainty-pressure energy rather than ordinary thermal motion. Nevertheless, for stationary isolated configurations with Newtonian self-gravity, the same scaling reasoning leads to a virial balance between quantum kinetic energy and gravitational potential energy, with possible additional terms if self-interactions, external potentials or boundary pressures are present.

%%%%%%%%%%%%%%%%%%%%%%%%%%%%%%%%%%%%%%%%%%
% Relativistic generalisation
%%%%%%%%%%%%%%%%%%%%%%%%%%%%%%%%%%%%%%%%%%

\subsection{The Relativistic Virial Theorem}
\label{sec:relativistic_virial}

The virial theorem admits relativistic generalisations, but their physical
interpretation requires care. Already in special relativity, the moment of
inertia entering Lagrange's identity must be built from the relativistic
momenta, and the theorem acquires corrections involving the trace of the
energy-momentum tensor. The relativistic Lagrange identity takes the form
\cite{Collins1978}
\begin{equation}
\frac{1}{2}\frac{d^{2}I_{r}}{dt^{2}} = U + K + \int_{V}\gamma\kappa\, dV, \qquad I_{r}\equiv\sum_{j=1}^{3}\int_{V}\frac{\rho\, x_{j}x_{j}}{\gamma}\, dV,
\label{eq:SR_virial}
\end{equation}
where $\gamma$ is the Lorentz factor, $\kappa$ the kinetic energy density of the relativistic particles, and $U$ the gravitational potential energy. In the low-velocity limit $\gamma\to1$, one has $I_{r}\to I$ and the ordinary Lagrange identity is recovered. In the ultrarelativistic limit of a gas of particles with negligible rest mass, the equilibrium relation approaches the Chandrasekhar result \cite{Chandrasekhar:1953,Chandrasekhar:1962},
\begin{equation}
K+U=0,
\label{eq:chandrasekhar}
\end{equation}
i.e., the total energy of the bound configuration tends to zero; this is the
regime relevant for radiation-pressure-supported stars and white dwarfs near
instability \cite{Collins1978}.

In full general relativity, two subtleties arise. The first one, for a generic
non-stationary, non-spherical system, energy is carried away by gravitational
waves, so there is no unique, model-independent virial theorem; any relativistic virial relation depends on the symmetry and stationarity assumptions of the configuration. Bonazzola formulated the theorem for the spherical, stationary case in full general relativity \cite{Bonazzola1973}, whilst a later approach gave a covariant 3+1 formulation valid for any stationary, asymptotically flat spacetime \cite{Gourgoulhon1994}. For such spacetimes, the virial theorem can be expressed as the vanishing of the two-dimensional and three-dimensional general-relativistic virial identities, the latter being the direct relativistic generalisation of the Newtonian virial theorem \cite{Nozawa1998}. These identities became standard consistency checks for numerical solutions of the Einstein equations, since they are satisfied only by converged solutions \cite{Bonazzola1973,Gourgoulhon1994,Nozawa1998}.

The second subtlety is associated with the virial theorem in relativistic gravity which can be derived from the scaling properties of the action, in close analogy with Derrick's scaling argument against the existence of stable solitons in non-linear field theories \cite{Derrick}. For a static scalar field in flat spacetime, with gradient and potential energies $S_{1}=\int(\nabla\Phi)^{2}d^{3}\mathbf{r}$ and $S_{2}=\int U(\Phi)\, d^{3}\mathbf{r}$, stationarity of the energy under a spatial dilation yields the virial identity
\begin{equation}
\int d^{3}\mathbf{r}
\left[\frac{(\nabla\Phi)^{2}}{3}+U(\Phi)\right]=0,
\label{eq:derrick}
\end{equation}
which excludes non-trivial static solitons for non-negative potentials. In general relativity, however, the Einstein--Hilbert action is not stationary in the naive way, because its Lagrangian density contains second derivatives of the metric. A complete virial identity in general relativity therefore requires the appropriate boundary term, namely the Gibbons--Hawking--York term, which renders the  variational principle well posed on a manifold with boundary \cite{Gibbons1977,York1972,Herdeiro1}. In fact, this construction through one-dimensional effective actions was possible, showing that a suitable choice of gauge, that is, of coordinates and metric-function parametrisation, can make both the gravitational sector and the boundary term non-contributing, so that the virial identity follows exclusively from the matter action \cite{Herdeiro1}. For static, spherical, asymptotically flat black holes and self-gravitating solitons, the same authors later obtained a master form of the virial identity, valid for any matter model, as an energy-momentum balance condition
\cite{Herdeiro2}:
\begin{equation}
\int_{r_{H}}^{\infty} r^{2}\sigma \left\{ \left(1-\frac{r_{H}}{r}\right) \left[ 2\left(T_{t}^{\,t}-T_{\mu}^{\mu}\right) +\left(\frac{1}{N}-1\right)\left(T_{r} {\,r}-T_{t}^{\,t}\right) \right] -\frac{2r_{H}}{r}\, T_{r}^{\,r} \right\} dr = 0,
\label{eq:master_virial}
\end{equation}
where $T_{\mu}^{\nu}$ is the energy-momentum tensor, $N(r)=1-2m(r)/r$, $r_{H}$ is the horizon radius (zero for solitons), and the metric is $ds^{2}=-N\sigma^{2}dt^{2}+dr^{2}/N+r^{2}d\Omega^{2}$. In the flat spacetime limit, Eq. \eqref{eq:master_virial} reduces to Deser's balance condition for the principal pressures, $\int_{\mathbb{R}^{3}}T_{i}^{\,i}\, d^{3}x=0$ \cite{Herdeiro2,Deser1976}. The Layzer--Irvine equation is recovered in the weak-field, sub-horizon limit of relativistic cosmological perturbation theory, and the boundary terms that complicate the relativistic virial theorem are the local analogue of the surface terms whose neglect underlies the standard cosmic energy equation. A consistent treatment of relativistic corrections to the virial balance of galaxy clusters or compact objects must therefore keep track of both the scaling of the action and the boundary conditions.

%%%%%%%%%%%%%%%%%%%%%%%%%%%%%%%%%%%%%%%%%%
% LI EQUATION
%%%%%%%%%%%%%%%%%%%%%%%%%%%%%%%%%%%%%%%%%%

\section{Layzer-Irvine Equation}\label{sec:LI}

There are two main derivations of the Layzer-Irvine equation that we shall peruse: one resorts to the scaling properties whilst the other arises from cosmological perturbation theory.
The first demonstration of the cosmic energy equation considers a local inhomogeneity associated to a system of $N$ interacting cold dark matter particles with individual masses $m_i$, and positions $\vec{x}_i$ in a reference frame co-moving with the Hubble flow $\Vec{x}_i$ such that the physical distances are obtained from these multiplied by the scale factor, $a(t)$, namely $\Vec{r}_i=a(t)\Vec{x}_i$. Their individual momentum is $\vec{p}_i=m_i \vec{v}_i$, where the peculiar velocity reads $\vec{v}_i=a(t)\dot{\vec{x}}_i=\dot{\vec{r}}_i-H\vec{r}_i$, where $H=\dot{a}/a$ is the Hubble parameter, the over-dot represents time derivatives and $i=1,...,N$ \cite{Gomes:2013}. Analogously to position, we can define the canonical momentum $P_i=ap_i$. This approach neglects nongravitational interactions, hence inhomogeneities are appreciable only on scales smaller than the Hubble length, and assumes that peculiar motion is nonrelativistic \cite{Peebles:book}. Hence, the Hamiltonian of this system is:
\begin{equation}
    \mathcal{H}=\mathcal{K}+\mathcal{U}~,
\end{equation}
where the peculiar kinetic energy, $\mathcal{K}$, and the peculiar potential energy, $\mathcal{U}$, are:
\begin{eqnarray}
    & \mathcal{K} = \sum_{i=1}^N\frac{p_i^2}{2m_i}~,\\
    & \mathcal{U} = -\frac{G}{2}\int \frac{(\rho(\vec{r})-\bar{\rho})(\rho(\vec{r'})-\bar{\rho})}{\|\vec{r}-\vec{r'}\|}d\vec{r}d\vec{r'}~.
\end{eqnarray}

The time derivative of the classical mechanical energy, $\varepsilon=K+U$ reads $\dot{\mathcal{E}}=\partial\mathcal{E}/\partial t$, and since the peculiar kinetic and potential energies scale as $\mathcal{K}\propto p_i^2=P_i^2a^{-2}\propto a^{-2}$ and $\mathcal{U}\propto \rho^2r^2\propto a^{-1}$, for fixed masses, positions and canonical momenta, we can derive:
\begin{equation}
    \dot{\mathcal{E}}+H\left(2\mathcal{K}+\mathcal{U}\right)=0~.
\end{equation}

This is the so-called Layzer-Irvine equation, or Dmitriev-Zeldovich equation, or cosmic energy equation. The arguments leading to its derivation are closely related to the scaling properties of the virial theorem \cite{Goldstein,Herdeiro1,Herdeiro2}.

The second demonstration of this equation comes from relativistic cosmological perturbation theory. However, while it still preserves the scaling properties (and could be derived following such recipe), this alternative derivation method is more suitable to correctly determine the effects of dark matter and dark energy, or modified gravity. A few initial considerations are needed in order to advance for the derivation of the cosmic equation.

A nearly homogeneous and isotropic Universe is described by the Robertson-Walker metric, $\gamma_{ij}=a^2(t)\delta_{ij}$, where the deviations are parametrised by the two gauge-invariant Bardeen scalar potentials, $\Phi$ and $\Psi$, in the line element as follows:
\begin{equation}
    ds^2=-(1+2\Phi)dt^2+(1-2\Psi)\gamma_{ij}dx^idx^j~,
\end{equation}
and we consider that the matter-energy content of the Universe behaves as a perfect fluid, i.e., its energy-momentum tensor is diagonal and of the form $T^{\mu\nu}=(\rho +p) ~u^{\mu}u^{\nu}+p ~g^{\mu\nu}$, where we denoted the 4-velocity by $u^{\mu}=(1,u^i)$, using the normalisation condition $u^{\mu}u_{\mu}=-1$.

In the Newtonian and sub-horizon regime, the peculiar velocity obeys the Euler equation obtained from energy-momentum conservation, while the gravitational potential is constrained by the Poisson equation following from the perturbed Einstein equations. For a matter-dominated Universe, $\rho\approx\rho_m$, we get:
\begin{equation}
    \dot{\vec{u}}_i+H\vec{u}_i=-\nabla_{r_i}\Phi~,
\end{equation}
where in cosmological perturbation theory the Newtonian advection term $a^{-1}(\vec{v}\cdot\nabla)\vec{v}$ can be neglected as it is second-order in smallness and becomes mathematically negligible when fluctuations are tiny, and we denote $\nabla_X =\frac{d}{dX}$, where $X$ is some quantity explicitly reported..

In general, the typical peculiar velocities of cosmic structures dominate over the flow velocity associated to the cosmic expansion rate, thus we can assume $\vec{u}_i \approx a ~\dot{x}_i=\vec{v}_{m~ i}$. Thus, the previous equation can be recast in a more convenient form:
\begin{equation}
    \frac{\partial}{\partial t}(a\vec{v}_m)=-a\nabla_r \Phi~.\label{eqn:0i}
\end{equation}

The perturbed Einstein's field equations also provide the evolution of matter density perturbations, which, in the subhorizon approximation, $k/a > H$, where $k$ is the wavenumber in Fourier space, are given by:
\begin{equation}
    \dot{\sigma}_m+3H\sigma_m=-\frac{1}{a}\nabla_x\cdot\left(\rho_m \vec{v}_m\right)~, \label{eqn:matterperturbations}
\end{equation}
where $\sigma_m=\delta\rho_m$ is the perturbation of the energy density, and the covariant derivative is taken with respect to the comoving coordinates, $x$. We note that the background equation is the usual one for a pressureless Universe:
\begin{equation}
    \dot{\rho}_m+3H\rho_m=0~.\label{eqn:background}
\end{equation}

The Layzer-Irvine equation can now be derived. We start by contracting Eq. (\ref{eqn:0i}) with $a\vec{v}_m\rho_m$, and integrating over the volume element $d^3r$, where a term $\int \nabla_r\left(a^2\vec{v}_m\rho_m\Phi d^3r\right)$ can be dropped as it corresponds to a total derivative for which the velocity and energy density fields vanish at infinity \cite{Gomes:2014}:
\begin{equation}
    \int a(\vec{v}_m\rho_m)\cdot \frac{\partial}{\partial t}(a\vec{v}_m) d^3r=- \int a^2\vec{v}_m\rho_m \nabla_r \Phi d^3r~.
\end{equation}

Using Eqs. (\ref{eqn:matterperturbations}) and (\ref{eqn:background}), realising that the kinetic energy is given by $K=1/2\int \rho v_m ^2 d^3r$, and integrating by parts the right hand side of the equation, one gets:
\begin{equation}
    \frac{\partial K}{\partial t}+2HK=- \int \Phi \frac{\partial}{\partial t}\left(\sigma_m d^3r\right) ~.
\end{equation}

Now, following Ref. \cite{Layzer:1963}, since the Bardeen potential satisfies the Poisson equation, i.e., $\Phi=-G\int \frac{\sigma(r',t)}{\|r-r'\|}d^3r'$, and defining the potential energy associated to the potential as $U=1/2\int \Phi \sigma_m d^3r$, after some algebra, we get:
\begin{equation}
    \frac{\partial}{\partial t}(K+U)+H(2K+U)=0~.
\end{equation}

This equation shows that the peculiar total (mechanical) energy, $\varepsilon=K+U$, is not conserved in an expanding background. The Hubble term accounts for the different scaling of kinetic and potential contributions. In fact, for a static Universe, $H=0$, and the mechanical energy of a gravitationally bound system, such as clusters of galaxies, remains constant, while for an expanding Universe, $H>0$, galaxies moving freely with the Hubble flow lose peculiar kinetic energy relative to the expanding grid (cosmological redshift). In a Newtonian approximation of an expanding sphere of matter, the expansion acts like a drag force on peculiar velocities, causing the local mechanical energy of a non-virialized system to decrease over time. Thus, the Layzer–Irvine equation generalizes the classical virial theorem by making explicit how cosmic expansion couples to the internal energetics of bound and collapsing structures, providing a bridge between local gravitational dynamics and the global expansion of the universe. In the stationary limit of a sufficiently relaxed bound object, the standard virial condition is recovered.

\subsection{Validity}
\label{sec:validity}

The Layzer-Irvine equation is a cosmological extension of the virial theorem, but at the same time it is an energy-balance relation for the peculiar kinetic and potential energies for non-relativistic matter inhomogeneities which evolve due to the expansion of the Universe. In fact, as previously seen, the peculiar energy of such gravitationally bound systems is not conserved, but rather evolves with the peculiar kinetic and gravitational potential energies scaling differently with the cosmic scale factor. Moreover, in the limit of a relaxed and sufficiently stationary bound system, the time derivative of the total peculiar energy becomes negligible and the usual virial relation is retrieved.

Notwithstanding, the derivation of this result relies on a set of assumptions which should be made explicit, especially when the equation is used as a diagnostic of dark-sector physics or modified gravity. We shall discuss the validity and limitations of such assumptions.

Firstly, the standard Layzer–Irvine equation assumes non-relativistic peculiar motion. The kinetic energy is defined from the peculiar velocity field, after subtracting the Hubble flow, and therefore the formalism is appropriate for cold matter perturbations such as galaxies, clusters and dark-matter haloes. It is not directly applicable to radiation, relativistic species, or systems whose internal velocities require a relativistic treatment. In fact, relativistic corrections may also become relevant for very compact objects, strong gravitational fields, or horizon-scale perturbations.

Additionally, the equation is usually derived in the weak-field and sub-horizon regime. In this limit, the gravitational potential is described by a Poisson-type equation and the dynamics of matter perturbations may be treated in a Newtonian or quasi-Newtonian way on a Friedmann–Lemaître–Robertson–Walker background. This approximation is well suited to many applications in structure formation, but it should not be extrapolated to super-horizon modes or to situations where the distinction between background and perturbation becomes gauge-sensitive.

Another point concerns the fact that the standard derivation assumes that the background is homogeneous and isotropic. The physical position of a particle is decomposed into a sum of a background expansion with a peculiar displacement. This split is meaningful when the inhomogeneity is localised within an otherwise smooth cosmological background. If large-scale backreaction, strong environmental effects or non-FLRW backgrounds are important, the interpretation of the Hubble term and of the peculiar energy becomes less straightforward.

We also assume that the matter component is cold, pressureless and collisionless. This is appropriate for the idealised cold dark matter component, but it neglects pressure gradients, viscosity, baryonic feedback, radiative cooling, magnetic fields and other non-gravitational processes. For baryonic systems, galaxy clusters, or hydrodynamical simulations, these effects can contribute to the energy budget and may mimic or obscure deviations from the standard virial relation.

As we have seen in the tensor virial equation, the system is assumed to be sufficiently localised so that surface terms can be neglected. This condition is the cosmological analogue of the boundary assumptions entering the ordinary virial theorem. In realistic applications, especially for galaxy clusters and dark-matter haloes, accretion, tidal fields, external pressure and mass exchange with the environment can generate non-negligible boundary terms. Therefore, an observed departure from the virial condition should not immediately be interpreted as evidence of dark-sector interactions or modified gravity.

Moreover, the standard Layzer–Irvine equation assumes that matter is minimally coupled and that there is no direct non-gravitational exchange of energy between matter and other cosmological components. In interacting dark-sector models, the matter continuity equation is modified by a source term. In modified gravity, the Euler equation, the Poisson equation, or even the conservation equation for the matter energy-momentum tensor may be altered. In either case, the standard Layzer–Irvine relation is no longer expected to hold in its original form. The deviations then encode the extra force, the non-conservation law, or the effective energy exchange introduced by the model.

Finally, the Layzer–Irvine equation should be distinguished from the statement of virial equilibrium. The former is a dynamical energy-balance equation valid during the evolution of matter perturbations, whereas the latter is a limiting relation for a relaxed system. A system may satisfy the Layzer–Irvine equation without being virialised. Conversely, an apparent violation of the virial relation in an observed cluster may reflect an unrelaxed dynamical state rather than new fundamental physics. This distinction is crucial when using galaxy clusters as probes of dark-matter–dark-energy interactions or of modified gravity.

These assumptions set limits to the domain in which the standard cosmic energy equation can be safely used. They also clarify why the Layzer–Irvine equation is useful as a diagnostic tool: any consistent extension of the dark sector or of gravity must specify how the peculiar kinetic energy, the gravitational potential energy, the matter continuity equation and the equation of motion are modified. The generalised Layzer–Irvine equations discussed in the next Section can therefore be understood as controlled violations of one or more of the assumptions underlying the standard relation.

%%%%%%%%%%%%%%%%%%%%%%%%%%%%%%%%%%%%%%%%%%
% Generalisations
%%%%%%%%%%%%%%%%%%%%%%%%%%%%%%%%%%%%%%%%%%
\section{Generalised Layzer-Irvine Equation}\label{sec:generalised}

We have seen two derivation methods for the cosmic energy equation when ordinary matter fields are present. It is straightforward to ask ourselves whether the existence of different types of matter or energy could also affect the evolution of the energy. Indeed, dark matter and dark energy, or equivalently modified gravity, pose this unavoidable question. We shall look into specific models to grasp the idea of how this question is answered either in the presence of dark matter-dark energy interaction or the existence of a modification of Einstein's theory. We note that there is a recent short review on generalisations on the Layzer-Irvine equation \cite{Gomes:2025proceedings}, which we shall follow closely in this section, as well as in Sec. \ref{sec:abell586} and add new discussion as well as new scenarios for each possibility, namely dark matter-dark energy models and modified gravity theories, extending that work.

\subsection{Dark Matter-Dark Energy Interaction}

It is widely known that dark matter, at least in the form of cold dark matter, may only weakly interact with ordinary matter. However, in principle, dark matter may interact with dark energy in different forms, hence one's dynamics influences the other. Therefore, for an expanding Universe which is dominated by the two dark components, the Friedmann equations are formally standard, but the continuity equation is modified \cite{Grigoris:2021,Zhao:2022ycr}:
\begin{eqnarray}
\label{eqn:dmde}
    &&\dot{\rho}_{DM}+3H\rho_{DM}=Q\\
    &&\dot{\rho}_{DE}+3H\rho_{DE}(1+w_{DE})=-Q~, \label{eqn:dmde2}
\end{eqnarray}
where the dark matter's equation of state parameter is zero as it is pressureless, and $Q$ denotes the source term which accounts for the energy flow between the dark sectors, and whose specific form depends on the interaction \cite{Bertolami:2007,Abdalla:2007,Abdalla:2009,Aljaf:2020eqh,Zhao:2022ycr}. We denote $\rho_{DM}$ as the homogeneous background energy density of dark matter in the expanding universe, and $\rho_{DE}$ as its dark energy counterpart. We shall analyse some of these forms. 

\subsubsection{Quintessence model with DE-DM interaction}

Dark energy may not be a cosmological constant, but rather a time-evolving dynamical function. This is the case of quintessence models. Moreover the quintessence model can be coupled with the dark matter field leading to a coupled quintessence model, usually characterised by a source term of the form $Q=\xi H \rho_{DM}$. In particular, there can exist a scaling relation between dark matter and dark energy of the form:
\begin{equation}
    \frac{\rho_{DE}}{\rho_{DM}}=a^\eta\frac{\Omega_{DE}}{\Omega_{DM}}~,
\end{equation}
where $\Omega_i=\frac{\rho_i}{\rho_{c0}}$, $i\in \{DM,DE\}$, being today's critical density $\rho_{c0}:=\rho_c(0)=\frac{3H^2(0)}{8\pi G}$. Moreover, the exponent $\eta$ is related to the model parameter $\xi$ via \cite{Bertolami:2007}:
\begin{equation}
    \xi=-\frac{\eta+3w_{DE}}{1+(\Omega_{DM0}/\Omega_{DE0})a^{-\eta}} ~.
\end{equation}

Introducing the mechanical kinetic energy density as $\rho_K=d(\frac{1}{a^2}\left<\frac{p^2}{m}\right>)/dV$, and the potential energy as $\rho_U=Md(-2\pi Ga^2 \rho_{DM}\int r\xi(r)dr)/dV$, with $M$ the cluster mass and $m $ the DM particles mass and using scaling properties, it is easy to check that $\rho_K \sim a^{-2}$, whilst $\rho_U\sim a^{\eta-1}$. Therefore, the Layzer-Irvine equation becomes \cite{Bertolami:2007}:
\begin{equation}
    \dot{\rho}_{DM}+H\left(2\rho_K+(1-\xi)\rho_U\right)=0~.
\end{equation}

Thus, the term $H(2\rho_K+\rho_U)$ represents the work done by clustering against cosmic expansion, while $\xi H\rho_U$ is the additional energy exchange due to dark-energy–dark-matter coupling.

For a sufficiently relaxed physical system, i.e., nearly stationary, the time derivative vanished and the virial ratio is:
\begin{equation}
    \frac{\rho_K}{\rho_U}=\frac{\xi-1}{2}~.
\end{equation}

\subsubsection{Generalised Chaplygin gas}

The Generalised Chaplygin gas (GCG) is an exotic cosmological fluid proposed to unify dark matter and dark energy by using a particular negative-pressure equation of state that interpolates between a dust-like behaviour at early times and a cosmological-constant–like behaviour at late times \cite{Bento:2002,Bilic:2002}. This model extends the Chaplygin gas which was originally proposed in aerodynamics as a mathematical approximation for computing the lifting force on an aeroplane's wing \cite{Chaplygin} but later used as a candidate for dark energy (see, e.g., Ref. \cite{Chaplygin:review} for a review).

The Generalised Chaplygin gas has the following equation of state \cite{Bento:2002,Bilic:2002}:
\begin{equation}
    p=-\frac{A}{\rho^{\alpha}}~,
\end{equation}
where $A$ is a real positive constant and $\alpha$ is a real number. There is a relationship between this scenario and the previous coupled quintessence model: $\eta=3(1+\alpha)$ \cite{Bertolami:2007}. Hence, the Layzer-Irvine equation can be easily found from the previous case:
\begin{equation}
    \dot{\rho}_{DM}+H\left(2\rho_K+\left(1-\frac{3(1+\alpha + w_{DE})}{1+(\Omega_{DM0}/\Omega_{DE0})a^{-3(1+\alpha)}} \right)\rho_U\right)=0~.
\end{equation}

\subsubsection{Coupled dark matter-dark energy}

The coupling between dark matter and dark energy may assume another form, namely the one with the source term as $Q=\xi H (\rho_{DM}+\rho_{DE})$ \cite{Abdalla:2007}. In this case, the Layzer-Irvine equation expressed in terms of total energy becomes:
\begin{equation}
    \frac{\partial}{\partial t}\left[K_{DM}+(1+b_{em})U_{DM}\right]+ H\left[(2-\bar{\zeta}) K_{DM}+(1+b_{em})(1-2\bar{\zeta})U_{DM}\right]=0~,
\end{equation}
where $b_{em}$ relates the local densities of dark energy and dark matter through $\delta\rho_{DE}=b_{em}\delta\rho_{DM}$, and $\bar{\zeta}=(1+b_{em})\zeta$, and is assumed to be constant. The kinetic energy is defined as $K_{DM}=1/2\int \delta\rho_{DM}\vec{v}^2_{DM}d^3r$, and the total potential energy as $U_{DM}=-G/2\int \int \frac{\delta\rho_{DM}(\vec{r})\delta\rho_{DM}(\vec{r'})}{\|\vec{r}-\vec{r'}\|}d^3\vec{r}d^3\vec{r'}$. In this case, for a relaxed system, the virial ratio is:
\begin{equation}
    \frac{K_{DM}}{U_{DM}}=-\frac{(1+b_{em})(1-2\bar{\zeta)}}{2-\bar{\zeta}}~.
\end{equation}

If instead the interaction is such that can be parametrised in the form \cite{Avelino:2012}:
\begin{equation}
    \frac{\partial K}{\partial t}=\alpha(t)HK~, \qquad \frac{\partial U}{\partial t}=\beta(t)HU~,
\end{equation}
then the Layzer-Irvine equation becomes:
\begin{equation}
    \dot{E}+H\left((2-\alpha)K+(1-\beta)U\right)=0~.
\end{equation}

\subsubsection{Dark Energy inhomogeneities}

The sound speed of quintessence Dark Energy models is the speed of light, $c$, hence DE perturbations in gravitational collapse are small, but in general they need not be. Let us consider two homogeneous concentric spherical patches, whose dynamics are described by the scale factors $a_1$, which we shall call background patch, and $a_2$, which we call a perturbed patch \cite{Gomes:2013}. Then, the peculiar velocity of a local inhomogeneity will be $\vec{v}_i(\vec{r_2}_i)=\Delta H a_2 \vec{x}_i$, where $\vec{x}$ are the comoving coordinates, such that the peculiar kinetic energy per unit mass and per $x^5$ (ensure dimensional consistency and match the specific spatial scaling behavior of the potential energy terms within the spherical collapse framework), and in units of $g$, is:
\begin{equation}
    K=G\frac{\mathcal{K}}{Mx^5}=\frac{G}{2x^5}\left<v_i^2\right>=\frac{3}{10}Ga^2_2 (\Delta H)^2 x^{-3}~,
\end{equation}
where the mass $M=\frac{4\pi}{3}\rho_1r_1^3=\frac{4\pi}{3}\rho_2r_2^3$. The potential energy can also be computed, and can be split into a sum of three parts, $\mathcal{U}_A,\mathcal{U}_B,\mathcal{U}_C$:
\begin{eqnarray}
    \frac{x^5}{G}U_A:=\mathcal{U}_A&&=-\frac{3}{5}\frac{GM_+^2}{r_2} \\
    \frac{x^5}{G}U_B:=\mathcal{U}_B&&= -\frac{3}{2}\frac{GM_-^2}{r_1}\left(1-\left(\frac{r_2}{r_1}\right)^2\right)\left(\frac{M_+}{M_-}-\left(\frac{r_2}{r_1}\right)^3\right)\\
    \frac{x^5}{G}U_c:=\mathcal{U}_C&&= -\frac{3}{4}\frac{GM^2_-}{r_1}\left(1-\left(\frac{r_2}{r_1}\right)^5\right)~,
\end{eqnarray}
where $M_+=\frac{4\pi}{3}\rho_+r^3_2$, $M_-=\frac{4\pi}{3}\rho_-r_1^3$, with $\rho_+=\rho_2-\rho_1$ and $\rho_-=-\rho_1$. Therefore, one can compute the time derivative of $E=\frac{G}{x^5}\mathcal{E}$, and arranging terms we get the Layzer-Irvine equation \cite{Gomes:2013}:
\begin{equation}
    \dot{E}+H_1\left(2(1+\beta)K+U\right)=0~,
\end{equation}
where $\beta:=-\frac{1}{H_1}\frac{\Delta f}{\Delta H}$, with $f_i:=\dot{H}_i+H^2_i+\frac{1}{2}a^{-3}_i$, and $i\in \{1,2\}$. Therefore, the existence of dark energy perturbations leads to a modification of the standard Layzer-Irvine equation (and subsequently the virial theorem) particularly associated with the kinetic term. We may further note by resorting to the acceleration equation for the scale factor (the Raychaudhury equation) that for homogeneous dark energy we have a vanishing $\beta$, whilst for inhomogeneous dark energy, this parameter is nonzero, despite being less than unity \cite{Gomes:2013}.

\subsubsection{Expanding Universe from a cosmological constant}

Another example of a generalisation of the cosmic energy equation is when we extend to a system of galaxies in an expanding universe with a cosmological constant \cite{Hameeda:2022}. In fact, the cosmological constant modifies the correlation energy of the clustered system itself, which measures how much pairwise gravitational interaction energy is stored because galaxies are statistically correlated rather than uniformly distributed. This leads to a modified cosmic energy equation, a modified clustering parameter, and a shifted virialisation condition.

Let us consider the thermodynamic description of a self-gravitating system of galaxies in an expanding background. For a system with internal energy, $W$, pressure, $P$, the first law of thermodynamics may be written as

\begin{equation}
  \frac{d}{dt}\left(Wa^{3}\right) + P\frac{d}{dt}\left(a^{3}\right) = 0 ~~ ,  
\end{equation}
where the $a^3$ is the expansion of the cosmological volume.

To the following we assume that the system can be treated statistically, with the effects of gravitational clustering encoded in a correlation energy. In the presence of a cosmological constant, the total correlation energy is written as

\begin{equation}
 U_{\Lambda} = U_{\epsilon} + U_{M}~, 
\end{equation}
where $U_{\epsilon}$ is the ordinary gravitational correlation contribution, including the softening prescription used in Ref.~\cite{Hameeda:2022}, and $U_{M}$ is the additional contribution associated with the cosmological constant. Thus, the cosmological constant contributes not only through the background expansion, but also through the correlation energy of the clustered system. The full expressions are as below:
\begin{eqnarray}
    U_{\epsilon}&&= \frac{-GN\rho m^2}{2}\int \frac{\xi(r)}{(r^2+\epsilon^2)^{1/2}}d^3r  ~, \\
    U_M &&= \frac{N\rho m}{2}\left(\frac{\ddot{a}}{2a}-\frac{\Lambda}{6}\right)\int r^2\xi(r)d^3r ~,
\end{eqnarray}
where $\xi(r)$ is the correlation function which gives the probability of finding another object in a given radius, $\epsilon$ is the softening parameter associated with the regularised Newtonian potential:
\begin{equation}
    \Phi_N(r)=-\frac{Gm^2}{(r^2+\epsilon^2)^{1/2}}~.
\end{equation}

Therefore, the conservation equation for the clustered galaxy system becomes  ~\cite{Hameeda:2022}
\begin{equation}
\frac{d}{dt} \left(K+U_{\Lambda}\right)+H\left[2K+U_{\Lambda}\left(1+\eta \right) \right] = 0 ~,
\end{equation}
where the kinetic energy of the system is denoted by $K$, and the $\eta$ is a parameter that encodes the correction induced by the modified correlation-energy terms, which is given by: 
\begin{equation}
    \eta = \frac{\epsilon^{2}U_{\epsilon}^{\prime}-3U_{M}}{U_{\Lambda}}~,
\end{equation}
where $U_{\epsilon}'$ is the derivative of $U_{\epsilon}$ with respect to $\epsilon$ divided by $\epsilon$.

Then, for a sufficiently relaxed gravitationally bound system, we get the generalised virial theorem:
\begin{equation}
    2K + U_{\Lambda}\left(1+\eta\right)=0~.
\end{equation}

From here, one can introduce the so-called clustering parameter as $b_{\Lambda}=-\frac{U_{\Lambda}}{2K}$. This parameter measures the ratio between the gravitational correlation energy and the kinetic energy. A larger value corresponds to stronger clustering. This is used for finding virialised solutions \cite{Hameeda:2022}.

Moreover, we note that the softening condition \cite{Hameeda:2022}:
\begin{equation}
    \Delta\Phi_{soft}= -G m^2\left[\frac{1}{\sqrt{r^2_{ij}+\epsilon^2}}-\frac{1}{r_{ij}}\right]
\end{equation}
vanishes when $\epsilon=0$, which is the limit in which galaxies are treated as true point particles, so their extended structure contributes no regularisation. For any nonzero $\epsilon$, the correction is nonzero at finite separation; it becomes negligible only in the large-separation limit $r_{ij}\gg \epsilon$, where the softened and Newtonian potentials agree approximately. Furthermore, since the full modified-potential contribution relative to Newtonian gravity is \cite{Hameeda:2022}:
\begin{equation}
    \Delta\Phi_M=\Delta\Phi_{soft} -\frac{m\Lambda r_{ij}}{6}+\frac{m\ddot{a}r^2_{ij}}{2a}
\end{equation}
which vanishes only if the softening, cosmological constant, and cosmic acceleration terms all vanish: $\epsilon=\Lambda=\ddot{a}=0$. That is, galaxies must be point-like, there must be no cosmological constant/dark energy term, and the background expansion must have zero acceleration. Under those conditions, $\Phi_M=\Phi_N$.

The novelty of this particular generalisation is that the cosmological constant is treated as more than a background expansion term. It changes the effective correlation energy of the clustered galaxy system and therefore modifies the clustering parameter and the virialisation condition. In this sense, the analysis provides a bridge between the thermodynamics of galaxy clustering and the accelerated expansion of the universe.

This example also illustrates a crucial remark. The Layzer--Irvine equation is not a rigid conservation law with a single universal form. Rather, it is an energy-balance relation whose precise structure depends on the gravitational interaction, the cosmological background and the definition of the correlation energy. The $\Lambda$CDM case therefore provides a concrete example of how the cosmic energy equation can be extended while retaining the standard Layzer--Irvine equation as a limiting case.

The new contribution of the analysis is therefore not merely a rederivation of the Layzer--Irvine equation. Rather, it embeds the Layzer--Irvine energy balance into a clustering framework where the cosmological constant changes the gravitational correlation energy, the clustering parameter, and the virialisation condition.

\subsection{Modified Gravity}

In modified gravity, in general, the most suitable derivation for the Layzer-Irvine equation is by resorting to the cosmological perturbation theory. The reason is to accommodate the freedom of the model to later constrain it. However, if one starts by a {\it a priori} defined model, then the derivation by scaling arguments can be easier. We shall look into two models of gravity: a scalar-tensor model, and an extension of $f(R)$ theories of gravity with a non-minimal matter-curvature coupling.

\subsubsection{Scalar-Tensor Gravity}

We consider an action of the form \cite{Winther:2013}:
\begin{equation}
    S=\int d^4x \sqrt{-g}\left[\frac{R}{16\pi G}+f(X,\phi)\right]+S_m[A^2(\phi)g_{\mu\nu},\Psi]~,
\end{equation}
where $f$ is a generic function of the scalar field and its kinetic term given by $X=-\frac{1}{2}\partial_{\lambda}\phi\partial^{\lambda}\phi$, and we have rescaled the metric field $g_{\mu\nu}$ by a conformal factor $A(\phi)$, and $\Phi$ are the matter fields.

The coupling of the scalar field to the metric field will induce an extra-force term in the geodesics equation, which in the non-relativistic limit becomes:
\begin{equation}
    \frac{\partial}{\partial t}(a \vec{v})+(a \vec{v})\frac{\partial \log A}{\partial t}=-a \nabla_r (\Phi_N+\log A)~,
\end{equation}
where $\Phi_N$ is the Newtonian potential, and $\log A$ behaves as an extra potential.
Thus, the Poisson equation is modified:
\begin{equation}
    \nabla_r^2\Phi_N=4\pi G \left(\delta\rho_J+(1+3c_s^2)\delta\rho_{\phi}\right)~,
\end{equation}
where $\delta\rho_J=A(\phi)\rho_m-\bar{A}(\phi)\bar{\rho}_m$ due to the coupling of $\phi$ with matter fields, an over-bar represents a quantity evaluated in the background, $c_s^2=\frac{\partial p_{\phi}}{\partial \rho_{\phi}}$ is the sound speed associated with the scalar field, and $p_{\phi},\rho_{\phi}$ are the pressure and energy density of the scalar field.
From the Bianchi identities, there follows a conservation equation. In this case, the energy-momentum tensor of matter fields is not conserved (although an effective energy-momentum tensor could be defined to be conserved). Perturbing this equation and subtracting the background evolution equation, we get:
\begin{equation}
    \frac{\left(a^3\dot{\delta \rho}\right)}{a^3}+\nabla_r(\rho_J \vec{v})-\rho_J \vec{v}\nabla_r\log A-\dot{(\log A)}\delta\rho_J -\bar{\rho}_J\frac{\partial}{\partial t}\log\frac{A}{\bar{A}}=0~.
\end{equation}

Contracting the geodesic equation in the non-relativistic limit with $a~\vec{v} \rho_J d^3r $, and following the procedure outlined in the second method explained in Sec. \ref{sec:LI}, we get \cite{Winther:2013}:
\begin{eqnarray}
 &&\frac{\partial }{\partial t} \left(K+U_N+U_{\log A}+U_A+U_{\nabla\phi}+U_f+U_{\dot{\phi}}\right) + H\left(2K+U-U_{\nabla\phi}-3U_f+3U_{\dot{\phi}}\right)\nonumber\\
 &&+H\left(\delta K-2\delta U_N-\delta U_{log A}-\delta U_A\right)=0~,   
\end{eqnarray}
where the usual kinetic and potential terms are computed considering $\delta\rho_J$ and the Newtonian potential $\Phi_N$, and the extra terms are:
\begin{align}
U_{\log A} &= -\frac{1}{4\pi G}\int d^3r \left(\nabla_r\Phi_N\right)\cdot(\nabla_r\log A)\\
U_A &= \int d^3r \left(\log A(\phi)-\log A(\overline{\phi})\right)\overline{\rho}_J\\
U_{\nabla\phi} &= \int d^3r f_X\frac{1}{2}(\nabla_r\phi)^2\\
U_{f} &= \int d^3r \left(g(X,\phi)-g(\overline{X},\overline{\phi})\right)\\
U_{\dot{\phi}} &= \int d^3r f_X\frac{1}{2}\left(\dot{\phi}^2-\dot{\overline{\phi}}^2\right)\\
\delta K &= \int d^3r \frac{1}{2}v^2\rho_J \left(\frac{\partial \log A}{\partial \log a}\right)\\
\delta U_N &= \frac{1}{4\pi G}\int d^3r \frac{\Phi_N}{2} \nabla_r^2\Phi_N\frac{\partial\log A}{\partial \log a}\\
\delta U_{\log A} &= \frac{1}{4\pi G}\int d^3r\log A \nabla_r^2\Phi_N\frac{\partial\log A}{\partial \log a}\\
\delta U_A &= \int d^3r \left(\log A(\phi)-\log A(\overline{\phi})\right)\overline{\rho}_J\left(\frac{\partial \log \overline{A}}{\partial \log a}\right)
\end{align}
with the $g$ function defined as $g(X,\phi) \equiv  f_X(X,\phi)X -f(X,\phi)$.

We note that this result is quite cumbersome due to the conformal transformation, which induces coupling terms and perturbations at linear order that contribute mostly for the potential energy.

\subsubsection{Non-minimal Matter-Curvature Coupling Model}
The non-minimal matter-curvature coupling gravity model is given by the action:
\begin{equation}
    S=\int d^4 x\sqrt{-g}\left(\frac{1}{2}f_1(R)+(1+f_2(R))\mathcal{L}\right)~,
\end{equation}
where both $f_1,f_2$ are functions of the Ricci scalar. This model renders a non-conservation law for the energy-momentum tensor of matter fields. Thus, from $\delta T^0_i$ perturbations in that equation and in the field equations, we get the following equation:
\begin{equation}
    \frac{\partial}{\partial t}(a v_m)=-a\nabla_r\left(\Phi+\delta\Phi_c-\dot{\Phi}_c v\right)~,
\end{equation}
where $\Phi_c=\ln f_2$, and $v$ is the potential velocity of the 4-velocity $u_i=-\partial_iv$. We note that we have not imposed the non-relativistic limit, hence $\delta \ln f_2$ which plays the role of a cosmological potential, in contrast with the Newtonian limit where the term $\ln f_2$ is of the same order as the Newtonian potential \cite{BertolamiMartins:2011,Ferreira:2019a,Ferreira:2019b,Gomes:2020,NMCJeans,Cassini,QuantumJeans}. This assumption is most suitable since it aims at dealing with clusters of galaxies, in opposition to the Newtonian limit for simulations up to astrophysical scales. Moreover, at cosmological scales we have a further term associated with the coupling effect, namely $\dot{\Phi}_cv$
We set $f_1=R$ as to examine the effects of a pure non-minimal coupling, and assume subhorizon approximation, $k/a>H$, where $k$ is the wavenumber in Fourier space. Contracting the previous equation with $a\vec{v}_m\rho_md^3r$, integrating over the volume, and by parts, we get:
\begin{equation}
    \frac{\partial}{\partial t}(K+U+U_{NMC})+H(2K+U+U_{NMC})=0~,
\end{equation}
where $U_{NMC}=\frac{1}{2}\int d^3 r\left(\delta\Phi_c-\dot{\Phi}_cv\right)\delta\rho_m$ is the potential energy associated with the non-minimal coupling.

As a final example, the virial theorem has been derived in the Newtonian limit of scalar-tensor fourth-order gravity, where the modified gravitational potential introduces Yukawa-like corrections that act as an effective dark-matter contribution to the virial balance \cite{Capolupo2021}. For the specific models examined, however, these contributions cannot account for the large dark-matter fractions inferred in isolated galaxies in virial equilibrium, indicating that such modifications cannot by themselves explain the flatness of galactic rotation curves \cite{Capolupo2021}. This illustrates how the virial theorem can serve as a discriminator between competing modified-gravity models.

\subsection{Other Scenarios}

The Layzer-Irvine equation has also been generalised for other scenarios, namely extra-dimensions for non-interacting dark energy, cosmic strings and p-branes \cite{Avelino:2012}.

In the first case, non-interacting dark matter in a $N+1$ Friedmann-Robertson-Walker Universe, where $N>2$, at fixed particle comoving coordinates, we get:
\begin{equation}
    \dot{E}+H(2K+(N-2)U)=0~.
\end{equation}

On the other hand, for a very large non-relativistic cosmic string loop, the total energy is the sum of the potential energy associated with the loop length, $U=\mu L \propto a$ with the kinetic energy associated to the loop motion, $K=\mu L\bar{v}^2/2\propto a^{-3}$, where $\mu$ is the energy per unit length, $L$ is the physical lenght of the loop, and $\bar{v}\propto a^{-1}$ is the loop velocity at a particular point. Hence, the Layzer-Irvine equation becomes \cite{Avelino:2012}:
\begin{equation}
    \dot{E}+H(3K+U)=0~.
\end{equation}

Finally, very large non-relativistic $p$-branes also modify the standard cosmic energy equation because its kinetic energy is given by $\sigma_pA\bar{v}^2/2\propto a^{-2-p}$ and its potential energy by $U=\sigma_pA\propto a^{p}$, where $\sigma_p$ and $A$ s the physical $p$-dimensional area of the $p$-branes, and $\sigma_p$ is the energy per unit $p$-dimensional area. Therefore, the Layzer-Irvine equation can be found \cite{Avelino:2012}:
\begin{equation}
    \dot{E}+H\left((2+p)K-pU\right)=0
\end{equation}

%%%%%%%%%%%%%%%%%%%%%%%%%%%%%%%%%%%%%%%%%%
% Nonvirialised
%%%%%%%%%%%%%%%%%%%%%%%%%%%%%%%%%%%%%%%%%%
\section{Non-virialised Systems}
\label{sec:nonvirialised}

A limitation of applying the usual virial theorem to galaxy clusters is that clusters are generally still accreting matter and may have not reached dynamical equilibrium. Therefore, the Layzer–Irvine equation is not merely an equilibrium condition, but a dynamical virial-balance equation from which one can estimate both a possible dark-matter–dark-energy interaction and the cluster’s departure from equilibrium \cite{Nonvirialised}.

The set Eqs. (\ref{eqn:dmde}, \ref{eqn:dmde2}) can be realised in the following parametrisation \cite{Nonvirialised}:
\begin{eqnarray}
&&\dot{\rho}_{\rm DM} + 3H\rho_{\rm DM} = 3H\left(\xi_1 \rho_{\rm DM}+\xi_2 \rho_{\rm DE}\right) \label{eq:DM_continuity}~,\\
&&\dot{\rho}_{\rm DE} + 3H\rho_{\rm DE}\left(1+\omega_{\rm DE}\right) = -3H\left(\xi_1 \rho_{\rm DM}+\xi_2 \rho_{\rm DE}\right) \label{eq:DE_continuity}~.
\end{eqnarray}

If $\xi_1$ and $\xi_2$ are such that are related to each other in the form \cite{Nonvirialised}:
\begin{equation}
\xi_1=\frac{\xi}{18}, \qquad \xi_2=-\frac{\xi}{6}\frac{\rho_{\rm DM}}{\rho_{\rm DE}} ~,
\label{eq:couplings}
\end{equation}
then the Layzer-Irvine equation becomes:
\begin{equation}
\dot{\rho} + H\left[\left(2-\frac{\xi}{3}\right)\rho_K + \left(1-\frac{\xi}{3}\right)\rho_U \right]
=0~,
\label{eq:LI_interacting}
\end{equation}
where $\rho_K$ and $\rho_U$ are the kinetic and gravitational potential energy densities of the dark-matter halo, respectively. In equilibrium, the virial relation becomes:
\begin{equation}
\frac{\rho_K}{\rho_U} = -\frac{1-\xi/3}{2-\xi/3}~,
\label{eq:virial_interacting}
\end{equation}
where $\xi<3$ given consistency conditions of the energy density’s convergence to equilibrium \cite{Nonvirialised}.

Taking into account these considerations, and assuming that the departure
of $\rho_K$ from balance being proportional to the departure of $\rho_U$, the virial relation for nonvirialised systems becomes:
\begin{equation}
\frac{\rho_K}{\rho_U} = -\frac{1-\xi/3}{2-\xi/3} - \frac{1}{\left(2-\xi/3\right)^2} \frac{\dot{\rho}_U}{H\rho_U}~,
\label{eq:nonvirial_ratio}
\end{equation}
where the additional term on the right hand side is known as departure-from-equilibrium factor, and is small in comparison with the first one, encoding also recent mergers, accretion, feedback, dynamical friction, numerical non-stationarity, and other departures from a relaxed state.

We note that $\xi$ is model dependent in this case, and that there in order to compute the departure from equilibrium, it is necessary to look into density profiles, and that $\dot{\rho}_U/H\rho_U$ is not a pure observable and depends on $\xi$. In fact, in Ref. \cite{Nonvirialised}, the authors estimate the departure from virial equilibrium by comparing the kinetic energy of each galaxy cluster, inferred from its X-ray temperature, with its gravitational potential energy, inferred from weak-lensing mass measurements. For a given value of the dark-matter–dark-energy coupling $\xi$, they determine the virial ratio expected if the cluster was in equilibrium and account for the difference between this prediction and the observed ratio. This difference represents the cluster’s departure from equilibrium and reflects effects such as ongoing accretion, mergers, and feedback. By requiring the equilibrium model, together with this correction, to reproduce the observed virial ratio, the authors constrain $\xi$. The calculation is repeated while varying the measured cluster properties within their observational uncertainties, obtaining a distribution of possible values of $\xi$. Finally, the results are consistent with no dark-matter–dark-energy interaction, while also suggesting that the clusters are not perfectly virialised.

In fact, a non-standard virial ratio has at least two possible origins, one is a true modification of the dark sector dynamics, such as a DM–DE energy exchange, whist the second corresponds to ordinary astrophysical or observational non-equilibrium effects, including mergers, accretion, feedback, and imperfect dynamical relaxation. Ref. \cite{Nonvirialised} supports the first possibility only weakly, while providing stronger evidence for the second, as real clusters are measurably out of equilibrium. Therefore, the Layzer–Irvine equation is best regarded as a diagnostic framework whose conclusions depend on how reliably the non-equilibrium term can be modelled or marginalised over.

%%%%%%%%%%%%%%%%%%%%%%%%%%%%%%%%%%%%%%%%%%
% Observations
%%%%%%%%%%%%%%%%%%%%%%%%%%%%%%%%%%%%%%%%%%

\section{Constraining the Dark Sector with Galaxy Clusters: The Case of Abell 586}
\label{sec:abell586}

The generalised virial relations derived in the previous sections can be applied directly to observational data, provided the target cluster is sufficiently relaxed for the departure-from-equilibrium term of Sec.~\ref{sec:nonvirialised} to be small. The Abell 586 cluster is a remarkable candidate for this purpose. Located at redshift $z=0.17$, it is sufficiently spherically symmetric in its X-ray surface brightness distribution, shows no offset between its X-ray and optical centroids, and is relaxed in the sense that it has not undergone a merging process in the last Gyr \cite{Cypriano:2005}. Because of these properties and the precision of its observed velocity dispersions and mass profiles, it has been used as a laboratory for testing gravity and the dark sector in the literature \cite{Gomes:2025proceedings}. Moreover, deviations from the standard virial theorem in this cluster have been interpreted as evidence for an interaction between dark components \cite{Bertolami:2007,Bertolami:2009,Bertolami:2012} or for modified gravity \cite{Gomes:2014}.

The main properties of this cluster have been found by Chandra and Gemini observations \cite{Cypriano:2005}: a total baryonic mass
\begin{equation}
M_{\rm bar}=M_{\rm gas}\left(1+0.16\sqrt{h_{70}}\right),
\label{eq:A586_Mbar}
\end{equation}
where the intracluster gas mass is $M_{\rm gas}=0.48\times10^{14}\,M_\odot$ and $h_{70}=H_0/(70\,{\rm km\,s^{-1}\,Mpc^{-1}})$; a radius $R=422\,{\rm kpc}$; and a velocity dispersion $\sigma_v$ measured by four independent methods, summarised in Table~\ref{tab:A586_sigma}.

\begin{table}[h!]
\caption{Velocity dispersion of Abell 586 from different observation
methods. Reproduced from Ref. \cite{Cypriano:2005}.}
\label{tab:A586_sigma}
\begin{tabular}{cc}
\toprule
\textbf{Method} & $\boldsymbol{\sigma_v}$ \textbf{(km/s)}\\
%\midrule
X-ray luminosity & $1015\pm500$\\
X-ray temperature & $1174\pm130$\\
Weak lensing & $1243\pm58$\\
Velocity distribution & $1161\pm196$\\
%\bottomrule
\end{tabular}
\end{table}

The observed virial ratio $K/U$ depends on the assumed density profile of the cluster. In the literature, three main density profiles have been used, namely the top-hat profile, the Navarro--Frenk--White (NFW) profile \cite{NFW:1996}, and the isothermal sphere profile. We note that the NFW profile is somewhat inaccurate for galaxy clusters, as it was derived from numerical simulations of galaxies; however, it is used mainly to validate the analysis against the other two profiles.

For the top-hat profile, corresponding to a constant density over the radius, the kinetic-to-potential energy ratio reads
\begin{equation}
\frac{K}{U} = \frac{\rho_K}{\rho_U} = -\frac{3\sigma_v^2\langle R\rangle}{GM},
\label{eq:A586_tophat}
\end{equation}
where $\langle R\rangle$ is the mean intergalactic radius. For the NFW profile \cite{NFW:1996}, characterised by a density $\rho_0$ and scale radius $r_0$, one obtains the following
\begin{equation}
\frac{K}{U} \equiv \frac{\rho_K}{\rho_W} = -\frac{3}{2}\frac{\sigma_v^2 r_0}{GM} \frac{\left[\left(1+\frac{R}{r_0}\right)\ln\left(1+\frac{R}{r_0}\right)-\frac{R}{r_0} \right]^2 }{ \left(1+\frac{R}{r_0}\right) \left[ \frac{1}{2}\left(1+\frac{R}{r_0}\right) -\ln\left(1+\frac{R}{r_0}\right) \right]},
\label{eq:A586_nfw}
\end{equation}
whist the isothermal sphere profile yields
\begin{equation}
\frac{K}{U} \equiv \frac{\rho_K}{\rho_U} = -\frac{3}{2}\frac{\sigma_v^2 R}{GM}.
\label{eq:A586_isothermal}
\end{equation}

Using the mean intergalactic radius $\langle R\rangle=223.6\,{\rm kpc}$ \cite{Bertolami:2012}, the observed virial ratio of Abell 586 can be computed for each combination of density profile and observational method. %The results are summarised in Table~\ref{tab:A586_ratio}.

%\begin{table}[H]
%\caption{Virial ratio for the Abell 586 cluster from different density
%profiles as a function of the observational method
%\cite{Bertolami:2012,Cypriano:2005}.}
%\label{tab:A586_ratio}
%\begin{tabular}{cccc}
%\toprule
%\textbf{Method} & \textbf{Top Hat} & \textbf{NFW} & \textbf{Isothermal}\\
%\midrule
%X-ray luminosity & $-0.516\pm0.516$ & $-0.408\pm0.407$ & $-0.353\pm0.352$\\
%X-ray temperature & $-0.691\pm0.190$ & $-0.545\pm0.150$ & $-0.472\pm0.130$\\
%Weak lensing & $-0.774\pm0.145$ & $-0.611\pm0.115$ & $-0.529\pm0.099$\\
%Velocity distribution & $-0.676\pm0.253$ & $-0.533\pm0.200$ & $-0.461\pm0.173$\\
%\bottomrule
%\end{tabular}
%\end{table}

In Ref. \cite{Bertolami:2012}, for each density profiles, the virial ratio was computed for this cluster. Using the values reported for each observation method and values in Table \ref{tab:A586_sigma}, arithmetic mean values for $K/U$ can be found, namely of $0.664$ for the top hat profile, of $0.524$ for the NFW and of $0.454$ for the isothermal one (we refer the reader to this reference for further details.

The deviations from the standard value $-1/2$ may signal the existence of an interaction in the dark sector \cite{Bertolami:2007,Bertolami:2012} or the effects of modified gravity \cite{Gomes:2014}. These deviations can also be compatible with no interaction given the uncertainty associated with the measurements and the equation of error propagation \cite{Bertolami:2012}. Inserting the observed ratios into the generalized virial relations of Sec.~\ref{sec:generalised} translates them directly into constraints on the interaction strength or on the parameters of the modified gravitational model. Nevertheless, the caveats of Secs.~\ref{sec:validity} and  \ref{sec:nonvirialised} apply: even for a relaxed cluster such as Abell 586, the observed virial ratio mixes the physical signal with the systematic uncertainty of the density-profile assumption, of the method used to estimate the velocity dispersion, and of the residual departure from equilibrium. In particular, the weak-lensing estimate is biased, in the sense that it involves correlations between the estimated mass and the velocity \cite{Bertolami:2012}. The case of Abell 586 therefore illustrates both the power and the limitations of the Layzer--Irvine equation as a diagnostic of the dark sector.

%%%%%%%%%%%%%%%%%%%%%%%%%%%%%%%%%%%%%%%%%%
% Gravothermal Catastrophe
%%%%%%%%%%%%%%%%%%%%%%%%%%%%%%%%%%%%%%%%%%

\section{Gravothermal Catastrophe}\label{sec:gravothermal}

Self-gravitating Newtonian systems differ fundamentally from ordinary thermodynamic systems because their long-range, attractive interaction gives them a negative heat capacity. This property underlies the gravothermal catastrophe: a self-gravitating system can transfer energy from a hotter, denser core to a cooler halo and, counter-intuitively, become hotter as it loses energy. The phenomenon was first identified by Antonov in the microcanonical statistical mechanics of self-gravitating systems and was named and developed further by Lynden-Bell and Wood \cite{Antonov,LyndenBell,Taruya,BinneyTremaine}.

Antonov's 1962 calculation of the Boltzmann entropy of point masses interacting via Newtonian gravity and confined to a spherical, perfectly reflecting box, under fixed mass $M$ and total energy $E<0$. He found that no local entropy maximum exists when the radius of the box exceeds a critical value proportional to $G M^2/|E|$, or, equivalently, no global entropy maximum exists at any radius, and the local maxima (metastable states) exist only for  $R<0.335 G M^2/|E|$ for a fixed negative energy, $E$. In terms of the central-to-edge density contrast $\Xi$, the critical values are $\lambda_c = 0.335$ and $\Xi_c =709$. Hence, isothermal equilibria can exist as formal solutions of the Lane–Emden equation at larger $\Xi$, but their entropy extremum is a saddle point rather than a maximum, so they are dynamically and thermodynamically unstable \cite{Antonov}.

The thermodynamic characterisation of the instability has been confirmed dynamically, namely by means of a linear perturbation analysis of a spherical, self-gravitating isothermal fluid of finite volume. It was shown that the onset of dynamical instability occurs exactly at the points identified by the thermodynamical analysis, for density contrasts of approximately 14, 32.1 and 709 under, respectively, constant temperature and pressure, constant temperature and volume, and constant energy and volume \cite{Sormani2013}. This esult suggests that the gravothermal catastrophe may be interpreted as a Jeans instability rediscovered in an inhomogeneous framework, with the instability of the fluid model developing on the dynamical timescale, while in the collisionless case some degree of collisionality appears to be required for the instability to set in \cite{Sormani2013}.

On the other hand, Lynden-Bell and Wood re-examined Antonov's result in 1968 and gave the instability its physical interpretation: self-gravitating systems have negative specific heat, so heat flowing from a hot core to a cool halo makes the core lose energy, contract, and become hotter rather than cooler, driving a runaway. They named this the gravothermal catastrophe and drew the analogy with the core–halo structure of red giants. They also showed that a single sufficiently centrally condensed isothermal sphere in a non-conducting box exhibits the same instability between its central and outer parts, establishing that the catastrophe is an internal thermal instability of gravitating matter, not an artifact of dividing the system artificially into two reservoirs \cite{LyndenBell}.

The virial theorem is the microscopic reason negative specific heat appears. For a statistically steady, self-gravitating $N$-body system, the (scalar) virial theorem states that $2K+U=0$, so the total energy is $E=K+U=-K$. Consequently, losing energy ($\Delta E<0$) forces $K$ to increase, i.e. the system heats up, as the specific heat is $C=dE/dT<0$, since $C=-3Nk_B/2$ for an ideal virialised system. The same reasoning appears as the tensor virial theorem in the general form $d^2I/dt^2=4K+2U$, where $I$ is the moment of inertia. Imposing statistical steadiness, the second time derivative of the moment of inertia becomes null, hence we recover $2K+U=0$. This was the reason why Lynden-Bell and Wood could phrase the gravothermal catastrophe directly in virial language: when the core gives heat to the halo, the core's virial balance is disturbed, its radius shrinks, and the potential energy released goes into kinetic energy. Moreover, in Ref. \cite{Taruya} this picture was numerically confirmed in 2005 with $N$-body simulations of the Antonov problem, showing that quasi-equilibrium states form before core collapse, that the system is well described by a sequence of stellar polytropes $P\propto\rho^{1+1/n}$, with time-varying exponent $n$, and that the catastrophe sets in at the critical values $\lambda_c=0.335$ and $\Xi_c =709$, in agreement with the thermodynamic prediction. They also extended the instability to stellar polytropes, which become gravothermally unstable for $n>5$.

In fact, this problem arises from two-body encounters driving the system towards an unattainable thermal equilibrium. In galaxies such encounters are too weak, but in globular clusters they act on astronomically interesting timescales and lead to core collapse, after which binary formation halts the runaway \cite{BinneyTremaine}.

The gravothermal catastrophe also admits a relativistic generalisation. In a self-gravitating relativistic classical gas, thermal energy itself gravitates, and a high-energy gravothermal instability arises in which the collapsing core is dominated by the gravitational mass of thermal energy rather than by rest mass \cite{Roupas2019}. The Newtonian Antonov instability and this relativistic counterpart can be regarded as two aspects of a single gravothermal instability: the low- and high-energy turning points appear as a double spiral in the caloric curve and approach each other as relativistic effects intensify, merging at a maximum rest compactness $2GmN/(Rc^{2})\simeq0.35$, beyond which no equilibrium exists \cite{Roupas2019}. It has even been argued that the ultra-hot core formed at the bounce of a core-collapse supernova could undergo this relativistic gravothermal instability and continue its collapse towards a black hole \cite{Roupas2019}. This relativistic extension is naturally coherent with the relativistic virial theorem of Sec.~\ref{sec:relativistic_virial}.

However, the gravothermal catastrophe can be the engine of Supermassive Black Hole seeds. This is an example when the negative specific heat has observable consequences at the highest masses and redshifts, as in this case the  gravitational collapse ends in a black hole \cite{Choquette:2019}.

    It is important, however, to distinguish mechanical virial balance from thermodynamic stability. During gravothermal evolution a system need not be far from virial equilibrium: it may evolve secularly through a sequence of approximately virialised states, while its core contracts and transfers energy to the outer regions. The virial condition is therefore a mechanical balance condition, not a stability criterion. Likewise, the Layzer–Irvine equation is a global energy-balance relation for the peculiar kinetic and potential energies; by itself it does not provide a heat-transport law, a conductivity, or a relaxation time. The gravothermal argument is therefore established only when the relevant transport mechanism is specified. In collisional stellar systems the transport is due to two-body relaxation, with characteristic relaxation time
\begin{equation}
    t_r\approx \frac{0.34\sigma^3}{G^2m\rho\ln \Lambda} ~,
\end{equation}

where $\sigma$ is the velocity dispersion, $m$ the typical stellar mass, $\rho$ the mass density, and $\ln\Lambda$ the Coulomb logarithm. In self-interacting dark matter haloes, the analogous transport is collisional heat conduction induced by dark-matter self-scattering, with a characteristic scattering time
\begin{equation}
    t_{\rm SI}\approx \frac{1}{\rho s_{\rm SI}v}
\end{equation}
where $s_{\rm SI}$ is the self-interaction cross section per unit mass and $v$ is a characteristic relative velocity. For effectively collisionless cold-dark-matter cluster haloes, ordinary two-body relaxation is much longer than the Hubble time, and no comparable collisional heat-conduction channel is present. Their departures from virial equilibrium are instead mainly associated with accretion, mergers, tidal fields, baryonic feedback, surface terms, and incomplete relaxation. We therefore do not infer a universal gravothermal floor in the Layzer–Irvine departure-from-equilibrium term for collisionless cluster haloes. Such a floor would require either an explicit transport model or calibration against simulations. Similarly, claims about positive specific heat in modified-gravity or modified-kinetic scenarios are model-dependent and should not be inferred from the Layzer–Irvine equation alone; they require a direct calculation of $C=\partial E/\partial T$ in the specified theory and under the chosen boundary conditions.

%%%%%%%%%%%%%%%%%%%%%%%%%%%%%%%%%%%%%%%%%%
% Conclusions
%%%%%%%%%%%%%%%%%%%%%%%%%%%%%%%%%%%%%%%%%%

\section{Conclusions}
\label{sec:conclusions}

In this review, we have visited the Layzer--Irvine equation, also known as the Dmitriev--Zeldovich or cosmic energy equation, which is an energy-balance relation for non-relativistic self-gravitating inhomogeneities embedded in an expanding cosmological background. Our aim was threefold: to present the physical content and assumptions of the standard relation, to review its generalisations in models with interacting dark sectors and in modified theories of gravity, and to connect the cosmic energy balance to the negative heat capacity and gravothermal evolution of self-gravitating systems.

Firstly, the virial theorem was presented from its classical and tensor formulations, as well as its quantum and relativistic counterparts, emphasising that it is an exact time-averaged identity rooted in the scaling properties of the interaction, rather than an equilibrium postulate. Zwicky's application to the Coma cluster illustrates both the power and the fragility of virial arguments as mass estimators. The Layzer--Irvine equation generalises this balance to an expanding background, where the peculiar energy of a bound system is not conserved, but evolves through a Hubble term that reflects the different scaling of kinetic and potential contributions. The standard virial relation is recovered only as the stationary limit of a sufficiently relaxed system.

A central outcome of this review is that the Layzer--Irvine equation is not a rigid conservation law with a single universal form, but a flexible tool whose  precise structure depends on the gravitational interaction, the cosmological background, and the definition of the relevant energy terms. Interacting quintessence, the generalised Chaplygin gas, coupled dark-sector models, dark-energy inhomogeneities, and a cosmological constant treated as a modification of the clustering correlation energy each shift the virialisation condition in model-specific ways. Similarly, scalar-tensor theories and non-minimal matter-curvature couplings introduce extra-force and non-conservation terms that appear directly as modifications of the cosmic energy equation. 

We have also analysed the limitations of this equation, whose standard version assumes non-relativistic peculiar motion, weak-field sub-horizon perturbations, a homogeneous and isotropic background, cold pressureless matter, negligible surface terms, and minimal coupling. Real galaxy clusters violate several of these idealisations through accretion, mergers, feedback, velocity anisotropy and tidal fields. Consequently, an observed departure from the standard virial condition cannot be interpreted unambiguously as evidence for dark-sector physics or modified gravity without modelling the dynamical state of the system. The analysis of non-virialised clusters is an example as the departure-from-equilibrium term absorbs ordinary astrophysical non-equilibrium effects, and current evidence for a dark-matter--dark-energy interaction remains weak compared with the evidence that clusters are really out of equilibrium.

%The gravothermal catastrophe completes this picture. The virial theorem itself does not fail in this instability; what fails is the assumption that virial equilibrium is thermodynamically stable. Because self-gravitating systems have negative heat capacity, a core that loses energy to its halo contracts and heats, driving the runaway first identified by Antonov and interpreted by Lynden--Bell and Wood. Since the Layzer--Irvine equation resolves the total energy into kinetic and potential parts whose separate evolution encodes contraction and heating, it is the natural framework for describing this process. Gravothermal evolution therefore sets a systematic floor on any non-equilibrium signal in the cosmic energy equation, which must be modelled or marginalised over before attributing a non-standard virial ratio to new physics.

The gravothermal catastrophe completes this picture, but with an important qualification. The virial theorem itself does not fail in this instability; what fails is the assumption that virial equilibrium is necessarily thermodynamically stable. Because isolated self-gravitating systems can have negative heat capacity, a core that loses energy may contract and heat up, driving the runaway first identified by Antonov and interpreted by Lynden–Bell and Wood. However, gravothermal evolution requires a heat-transport mechanism and a corresponding secular timescale. The Layzer–Irvine equation supplies the global mechanical energy balance, but not the transport law. Therefore, gravothermal corrections to virial departures should be included for collisional stellar systems and self-interacting dark-matter haloes, where the relevant relaxation or scattering mechanism is known, while for effectively collisionless cluster haloes they should be treated only as a model-dependent possibility rather than as a universal systematic floor.

The outlook follows naturally. The Layzer--Irvine equation is best regarded as a complementary probe of the dark sector and of gravity, to be combined with multimessenger cosmological observations and with detailed modelling of cluster dynamical states. A systematic comparison of the generalised relations against simulations and against large, well-characterised cluster samples would clarify whether deviations from the standard virial balance can ever be turned into a discriminating test of interacting dark energy and modified gravity, rather than a consistency check. We hope that this review provides a useful map of that programme and of the pitfalls that any such test must avoid.

\end{document}